\documentclass[sigconf,natbib=false,nonacm=true]{acmart}
\AtBeginDocument{%
  }

\setcopyright{none}
\acmYear{2026}

\usepackage{multirow}

\RequirePackage[
  datamodel=acmdatamodel,
  style=acmnumeric,
  ]{biblatex}

\begin{document}

\title{Sleep Stage Monitoring: Sensing Modalities, Systems, and Trade-offs}

\author{Alec Zettel}
\affiliation{
  \institution{University of Michigan}
  \city{Ann Arbor}
  \country{USA}}
\email{adzettel@umich.edu}

\author{Matthew Greenbaum}
\affiliation{
  \institution{University of Michigan}
  \city{Ann Arbor}
  \country{USA}}
\email{mattgr@umich.edu}

\author{Yihang Yin}
\affiliation{
  \institution{University of Michigan}
  \city{Ann Arbor}
  \country{USA}}
\email{fredyin@umich.edu}

\author{Jiale Zhang}
\affiliation{
  \institution{University of Michigan}
  \city{Ann Arbor}
  \country{USA}}
\email{jiale@umich.edu}

\author{Pei Zhang}
\affiliation{
  \institution{University of Michigan}
  \city{Ann Arbor}
  \country{USA}}
\email{peizhang@umich.edu}

\begin{abstract}
Sleep stage monitoring supports the assessment of sleep quality and
sleep disorders, but clinical polysomnography (PSG) is costly and
intrusive for routine, long-term use. Alternative systems estimate
sleep stages using physiological signals collected by wearable and
contactless sensors. This survey examines the relationship between
these signals and sleep stages, and reviews sensing modalities
including EEG headbands, ECG chestbands, wrist-worn devices, smart
rings, bed-based vibration sensors, microphones, and radio-frequency
systems. We compare their signal acquisition methods, processing and
learning pipelines, validation practices, and deployment trade-offs.
The surveyed studies illustrate a central tension between physiological
specificity and monitoring convenience: direct neural measurements
support fine-grained staging, whereas less intrusive systems rely on
indirect cardiovascular, respiratory, and movement cues. Reported
performance also varies with the number of stage classes, reference
labels, participant populations, and evaluation settings, limiting
direct comparisons across systems. We highlight the need for
independent, standardized validation and robust evaluation under
real-world conditions. Rather than identifying a universally superior
modality, this survey provides a framework for selecting sleep
monitoring systems according to the required staging detail,
acceptable sensing burden, and intended deployment context.
\end{abstract}

\maketitle

\section{Introduction}

Sleep stage monitoring, or sleep staging, is the classification of sleep into different stages. The data are used to diagnose sleep disorders such as insomnia, narcolepsy, and obstructive sleep apnea. The American Academy of Sleep Medicine (AASM) defines five stages: Wakefulness (W), Non-Rapid Eye Movement (NREM) 1--3 (N1--3), and Rapid Eye Movement (REM)~\cite{AASM23}.

Clinically, the gold standard for sleep stage monitoring is polysomnography (PSG). PSG requires the patient to sleep while attached to medical equipment, which records metrics including electroencephalogram (EEG), electrooculogram (EOG), electromyogram (EMG), electrocardiogram (ECG), respiration, oxygen saturation, body position, heart rate, movement, and possibly other data. While accepted to be definitive, PSG requires human scorers to assign stages to 30-second ``epochs'' (i.e., epoch-by-epoch, EBE), either manually or with the help of automation, and consequently suffers from inter-scorer variability~\cite{Younes2016InterScorer}. Additionally, the cost, intrusiveness, and inconvenience of medical equipment are prohibitive for everyday consumer use.

Various attempts have been made to mimic or to supplement PSG. These attempts infer sleep stages from a subset of PSG metrics, either measured directly or indirectly. Section~\ref{sec:metrics} describes the metrics used in sleep staging. Section~\ref{sec:modalities} reviews sensing modalities, including wearable and contactless methods. Section~\ref{sec:discussion} compares these modalities, while Section~\ref{sec:future} outlines open challenges and future research directions. Finally, Section~\ref{sec:conclusion} concludes the survey.

\section{Relevant Metrics for Sleep Stage Monitoring}\label{sec:metrics}
Different sleep stages are associated with changes in cardiovascular, neural, respiratory, and muscular activity. Certain physiological factors are clinically associated with different sleep stages, such as neural tracking of EEG frequency bands, while others, such as respiratory rate, enable researchers to infer sleep stages through changes in physiological activity.
\begin{table}[t]
    \caption{Physiological Factors Related to Sleep Staging}
    \label{tab:Physiological_Factors}
    \centering
    \begin{tabular}{ll}
        \toprule
        \textbf{Physiological System} & \textbf{Relevant Metrics} \\
        \midrule
        Cardiovascular & Heart Rate, HRV \\
        Motor & Movement Frequency, Intensity \\
        Neural & EEG Frequency Bands, Spectral Power \\
        Ocular & Eye Movements \\
        Respiratory & Respiratory Rate, Variability \\
        \bottomrule
    \end{tabular}
\end{table}

\subsection{Cardiovascular Activity}
In terms of cardiovascular activity, heart rate variability (HRV) can provide insight into REM and NREM sleep patterns, as well as the transition from wakefulness to sleep. HRV is based on the assessment of variations in successive heartbeat intervals, which indicate sympathetic and parasympathetic modulations of cardiovascular function~\cite{Tobaldini2013}. The transition from wakefulness to NREM sleep is associated with increased parasympathetic modulation. The transition from NREM to REM sleep is associated with reduced parasympathetic modulation and increased sympathetic activity, which can be characterized through HRV analysis~\cite{Tobaldini2013}.

Heart rate and HRV can be measured through the usage of electrocardiogram (ECG) electrodes recording the electrical activity of the heart. Photoplethysmography (PPG) sensors can also be used to optically measure changes in blood volume.

\subsection{Motor Activity}
In terms of motor activity, actigraphy, which is a method for using movement data for sleep tracking, relies on motor activity for sleep pattern prediction. The literature shows that actigraphy is commonly used in consumer devices to distinguish between ``light sleep'' and ``deep sleep.'' This is performed by associating frequent and large movements with being more wakeful, and infrequent and smaller movements with sleeping. Actigraphy is insufficient as the sole metric to reliably track all five sleep stages; Yuan et al.~\cite{Yuan2024} report that the highest average five-stage accuracy among the studies reviewed was 42.5\%.

Accelerometers, gyroscopes, and vision-based methods can be used to track motor activity. The frequency and intensity of body movements throughout sleep can be derived from linear acceleration and angular motion from these sensors.

\subsection{Neural Activity}
Neurological activity, monitored via EEG, is largely used as the standard for sleep stage monitoring. EEG features such as sleep spindles, which are bursts of waves in the 11--16~Hz range with a duration $\geq 0.5$ seconds, K-complexes, which are waves lasting $\geq 0.5$ seconds over the frontal cortex, and amplitude are among the features most commonly used for sleep stage monitoring~\cite{Carley2016}.
\begin{figure}[t]
    \centering
    \includegraphics[width=\columnwidth]{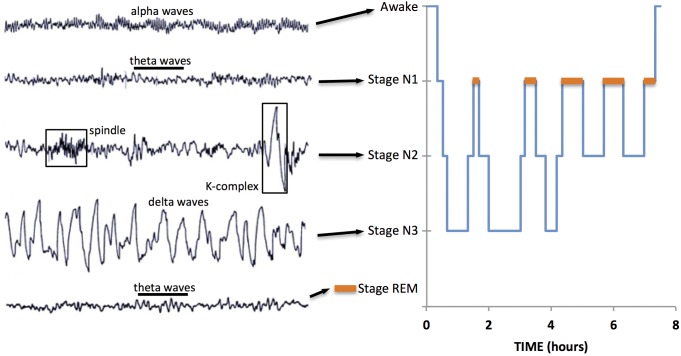}
    \caption{EEG characteristics of sleep stages and
    typical nocturnal sleep organization.
    Reproduced from Carley and Farabi (2016)
    \cite{Carley2016}, licensed under CC BY-NC-ND 3.0.}
    \label{fig:sleep_eeg}
\end{figure}
In terms of the specific sleep stages, waking can be seen in an EEG through alpha activity in the 8--13~Hz range, N1 can be seen through a decrease in alpha activity and an increase in theta activity in the 4--7~Hz range, N2 can be seen through sleep spindles and K-complexes, N3 can be seen through high-amplitude, low-frequency delta waves, and REM sleep can be seen through low-amplitude, mixed-frequency activity. It should be noted that both REM and wakefulness exhibit low-amplitude, mixed-frequency EEG activity, which makes distinguishing them via EEG alone difficult~\cite{AASM23}. Fig.~\ref{fig:sleep_eeg} shows how the different characteristics of EEG waves can enable researchers to characterize different sleep stages.

EEG electrodes, which record electrical potential differences between locations on the scalp, can be used to record neural activity for sleep staging. The signals acquired from the probes can be used to identify frequency bands, sleep spindles, and K-complexes associated with different sleep stages.

\subsection{Ocular Activity}
Ocular activity, tracked through eye movement, can be used to distinguish REM sleep from NREM sleep as well as to identify transitions from wakefulness to sleep. During wakefulness, ocular activity shows blinking and scanning movements; this transitions to slow, rolling eye movements during the onset of N1 sleep. During the N2 and N3 sleep stages, eye movement activity is minimal. REM sleep can be characterized by bursts of rapid eye movements~\cite{AASM23}.
Given that rapid eye movements can also be observed during wakefulness, and that eye movements are not continuously present during REM sleep, ocular activity alone is insufficient for reliably differentiating sleep stages.
Ocular activity can be tracked via electrooculogram (EOG) electrodes placed near the eyes, which detect changes in electric potential due to eye movement. Vision-based methods can also be used to track eye movements in a less invasive manner.

\subsection{Respiratory Activity}
Respiratory activity,  tracked through changes in breathing rate, rhythm, and variability in breaths, also provides insights into sleep staging. In the transition between wakefulness and NREM, ventilation generally decreases and breathing becomes more regular. REM sleep is associated with irregular breathing and fluctuations in respiratory rate, breath duration, and tidal volume \cite{Choudhary2009}.
Respiratory rate is best used in combination with other metrics for sleep staging, given that conditions such as sleep apnea might disrupt normal breathing patterns independently of the given sleep stage \cite{Choudhary2009}.
Respiratory activity can be measured using respiratory inductance plethysmography (RIP) belts, which are used to track abdominal expansion during breathing. Airflow sensors can also monitor breathing patterns at the face and nose. Additionally, contactless methods, such as radar, can be used to estimate respiratory rate and variability by tracking chest movements.

\section{Sensing Modalities}\label{sec:modalities}
In this section, we will discuss various devices and form factors for collecting relevant signals, their signal processing and learning pipelines, accuracy, comfort, and real-world deployment trade-offs, as well as applicable commercial counterparts. 

\subsection{Headband}
There exist commercial products in the form of headbands, typically employing dry EEG electrodes. Compared to PSG, dry electrodes do not require conductive gel or abrasive paste, and thus are more convenient and suitable for home use. However, the headband is still among the more intrusive form factors.

\begin{figure}[htb]
  \centering
  \includegraphics[width=\linewidth]{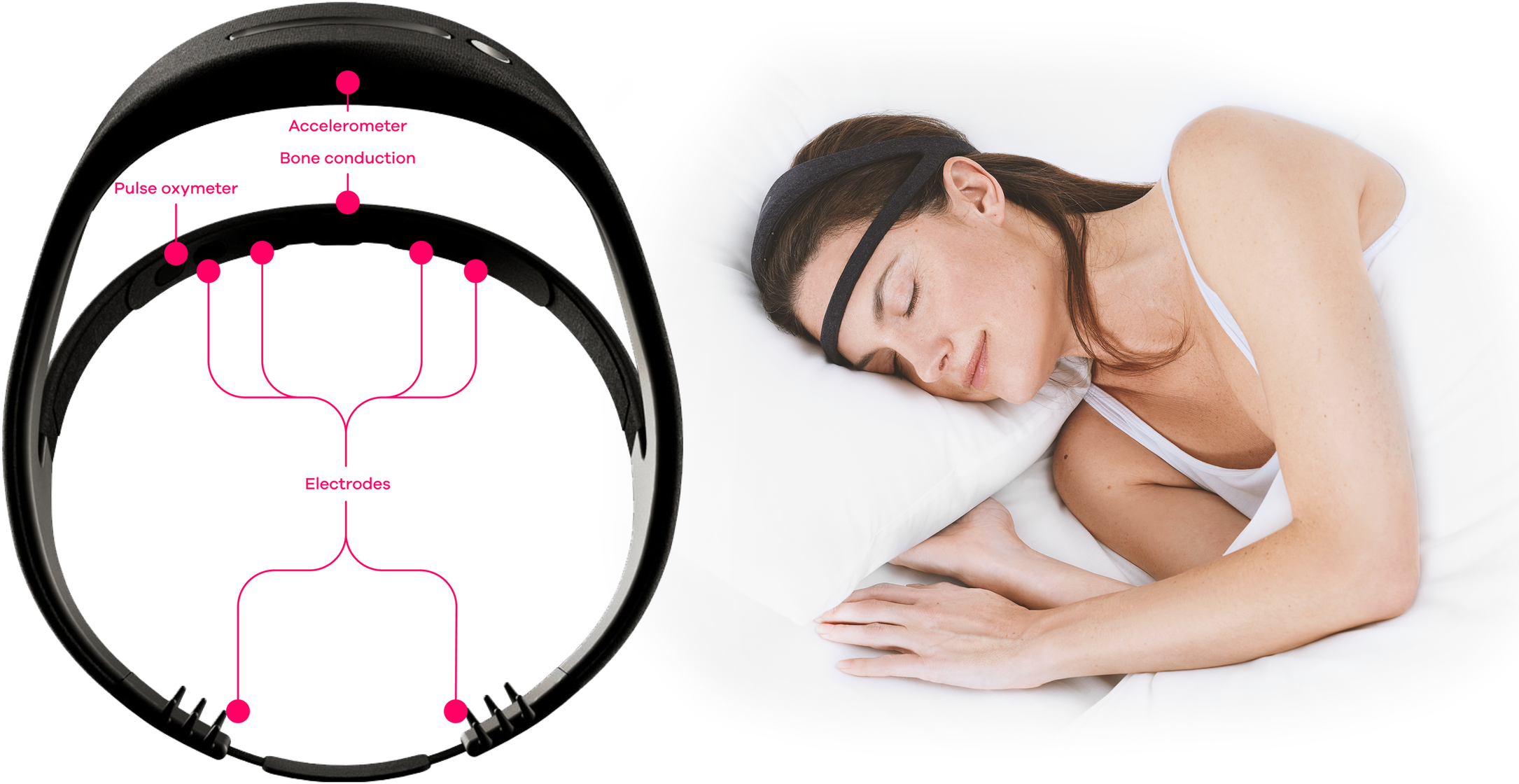}
  \caption{Dreem 2 EEG headband showing its sensor layout and wearing position. Reproduced from~\cite{BudapestSleep2023} under the CC BY 4.0 license.}
  \label{fig:dreem}
\end{figure}

The \textbf{Dreem Headband}, shown in Figure~\ref{fig:dreem} (with the newer version called Waveband), is a commercial wearable device by Beacon Biosignals~\cite{BeaconBiosignalsWaveband}. It is equipped with (1) five dry EEG electrodes to capture seven EEG derivations, sampled at 250~Hz and band-pass filtered from 0.4--35~Hz, similar to the filtering used for PSG in the study; (2) an oximeter to measure heart rate; and (3) an accelerometer to measure respiration rate and variability, body position, and motion~\cite{Arnal20Dreem}. The data are stored on-device, then transmitted to a mobile device. For the research, the raw sensor signals are exported. Physiological features are extracted and fed into a pretrained long short-term memory (LSTM) neural network, which classifies each epoch based on features extracted from itself and the last 30 epochs as context. This temporal context is intended to mirror the reasoning used by human scorers. Finally, a softmax output is used to classify each epoch into five stages (W, N1--3, REM) as described by the AASM manual.

Validation of the Dreem Headband included 25 participants in the final analysis, each monitored for a single night against simultaneous clinical PSG. Five nights of data were excluded due to device malfunction, and three were excluded due to abnormal sleep. However, the URL to the dataset hosted on AWS has since become defunct. The study assesses the fidelity of EEG signals, accuracy of heart rate and respiration rate, and agreement of sleep staging between the headband and PSG. For EEG, the dry electrodes achieved a mean percentage error (MPE) in relative spectral power of approximately 15--16\% for alpha, beta, and delta bands, and 10\% for the theta band. The mean absolute error (MAE) is 1.2~bpm for heart rate, 0.3~cpm for respiratory rate, and 3.2\% for respiratory rate variability. Sleep staging achieved 83.5\% EBE accuracy and a weighted F1 score of 83.8\% against a consensus of 5 human scorers. In comparison, individual human scorers, when benchmarked against consensus, achieved an average accuracy of 86.4\% and an average F1 score of 86.3\%.

\subsection{Chestband}\label{sec:chestband}
Chestbands are elastic straps that are worn around the center of the chest, near the thorax. The primary sensor is a dry electrode that measures a single-lead electrocardiogram (ECG) and is often coupled with an accelerometer and flex sensors. Due to the lack of EEG recording, sleep stages are inferred from cardiovascular, respiratory, and motor activity described in Table~\ref{tab:Physiological_Factors}. Typically, this is done with heart rate variability (HRV) calculated from inter-beat intervals (IBIs) measured between successive R-peaks. Due to proximity to the heart, chest ECG measurements can be more accurate than measurements obtained through other sensing modalities, such as photoplethysmography (PPG) performed on the wrist or finger. In one comparison, the Polar H10 strap correctly detected 99.6\% of RR intervals against 94.6\% for a medical ECG Holter~\cite{GilgenAmmann2019}. The chestband form factor is less intrusive than the headband, but still requires a device worn around the midsection each night. Commercial examples include the Polar H10, Movesense, Zephyr BioHarness, and Hexoskin. 

Topalidis et al. present a sleep staging pipeline that utilizes only the IBI measurements from the Polar H10 chestband~\cite{Topalidis2023}. The device records ECG through two electrodes on its strap and streams data to a paired mobile device via Bluetooth. 
\begin{figure}[htb]
  \centering
  \includegraphics[width=\linewidth]{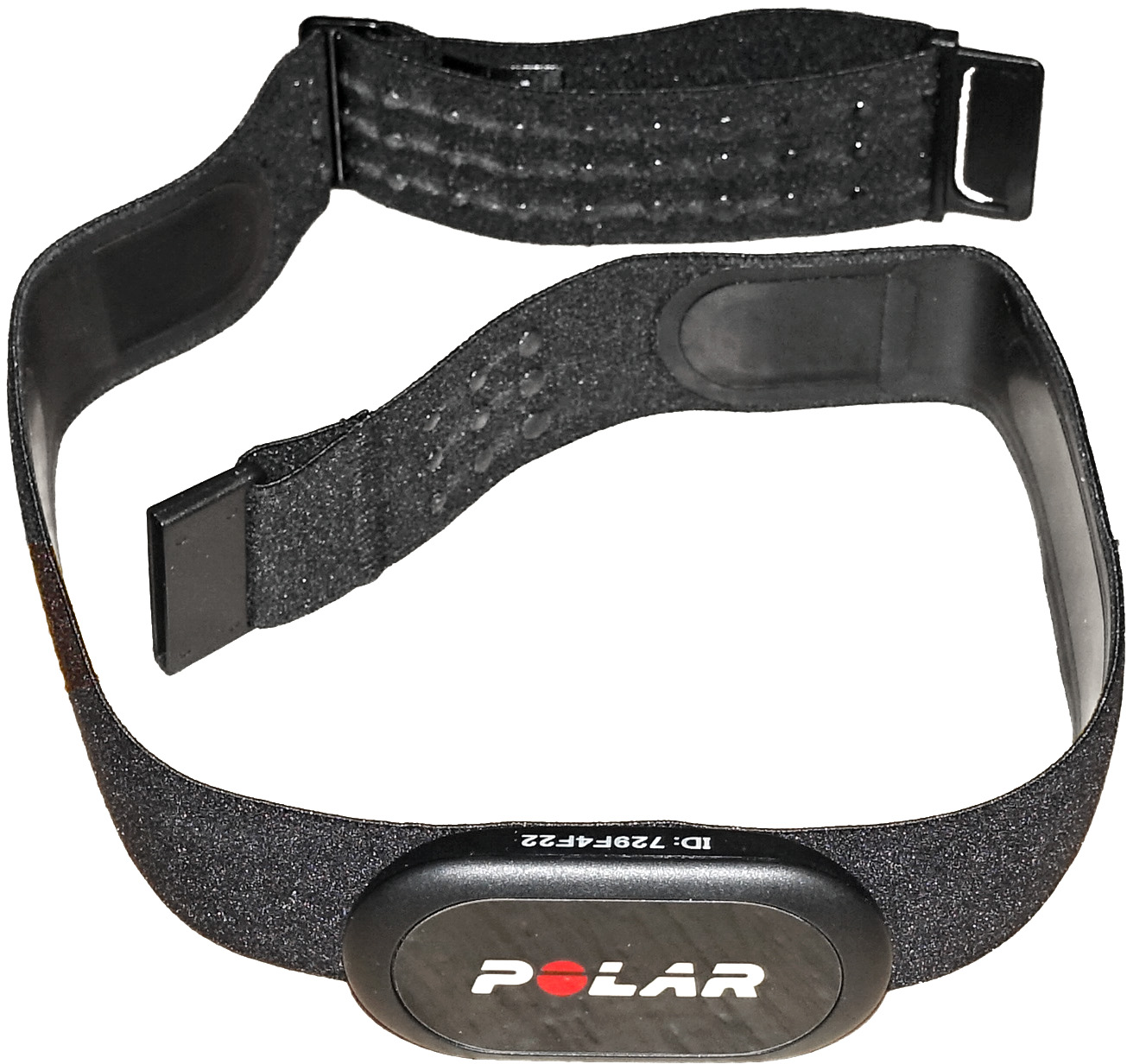}
  \caption{Polar H10 chestband. Photograph by Tiia Monto, licensed under CC BY-SA 3.0~\cite{PolarH10Image}.}
  \label{fig:polarH10}
\end{figure}

Signal preprocessing consists of a 5~Hz high-pass filter. R-peaks are detected, and implausible intervals less than 0.3~s or longer than 2~s are linearly interpolated. The series is then resampled at 2~Hz and z-scored. This pipeline differs from earlier feature-based approaches by using the IBI series directly in its network instead of HRV features. The classifier itself is a multi-resolution convolutional neural network (MCNN) based on Sridhar et al.~\cite{Sridhar2020}. It is then followed by a feature recalibration layer, a bidirectional LSTM, and attention-based temporal context encoders. An entire night's recording is passed in, and each 30-second epoch is assigned one of 4 classes: Wake, Light (combined N1 and N2), Deep (N3), and REM. 

The model was trained on 8,898 manually scored full-night PSG recordings using IBIs from the PSG ECG channel. It was then fine-tuned with transfer learning on 102 participants who wore the H10 and an arm-worn PPG sensor (Polar Verity Sense) during a standard PSG. In 4-fold cross-validation on the PSG data, the model achieved 82.1\% EBE accuracy ($\kappa = 0.76$).  On the wearables, it achieved 80.3\% accuracy
($\kappa = 0.69$) with the H10 and 81\% ($\kappa = 0.69$) with the Verity Sense, although H10 accuracy varied widely between folds, from roughly 59\% to 92\%. For comparison, human scorers agree on roughly 88\% of epochs when staging four classes. Wake after sleep onset and total sleep time were close to PSG (ICC = 0.9), while time in deep sleep agreed least (ICC = 0.6). 

The work has several limitations. Staging is limited to four rather than five classes, and deep sleep classification is particularly unreliable. The training datasets are not public,  and multiple conflicts of interest are noted. Notably, however, the MCNN is not tied to the chest form factor and can be applied to any form factor that measures IBIs. 

\subsection{Wrist}
Wrist-worn devices are the most common form factor for consumer sleep tracking. Early wrist devices were able to distinguish between sleep and wake through accelerometers alone, but were unable to reliably distinguish between different sleep stages ~\cite{Yuan2024}. Modern smartwatches also include an optical PPG sensor, which can measure heart rate, IBI, and HRV. Pipelines similar to those described in Section~\ref{sec:chestband} can be used for sleep stage classification: HRV and movement features are computed for each 30-second epoch and classified into one of the four stages (Wake, Light, Deep, REM). The primary difference is in signal quality and comfort. Wrist PPG is more susceptible to noise than chest ECG, but the wrist form factor is less intrusive than a band that covers the person's midsection. 

In research settings, wrist PPG can approach chest-level agreement. Fonseca et al.\ reported $\kappa = 0.42$ in healthy adults~\cite{Fonseca2017}, and a later version reached $\kappa = 0.62$ (76.4\% accuracy) in 292 patients with a range of sleep disorders~\cite{Wulterkens2021}. A deep learning model trained on raw PPG from 2,374 patients achieved $\kappa = 0.75$, comparable to the ECG models discussed above~\cite{Kotzen2023}.

However, commercial watches generally exhibit lower and more variable performance. A comparison of six wrist devices against PSG presented in~\cite{Schyvens2025} showed four-class $\kappa$ ranging from 0.21 to 0.53. All devices detected over 90\% of sleep epochs but only 29--52\% of wake epochs, so they systematically overestimate sleep efficiency. An independent multicenter study of 11 trackers found similar results for watches ($\kappa = 0.30$--$0.42$)~\cite{Lee2023}. Due to the proprietary nature of these algorithms, and their ability to change with firmware updates, published accuracy may not reflect the version a user is running. There are also practical constraints affecting this form factor: most smartwatches are used throughout the day, requiring them to be charged. This competes with overnight wear.

\subsection{Ring}
Smart ring staging applies the same PPG-based approach as wrist-worn devices, but measures signals at the finger. Smart rings tend to give cleaner pulse signals due to weaker movement artifacts and stronger perfusion. A ring is also the least intrusive form factor mentioned so far.  Example smart rings include the Oura ring and the Samsung Galaxy Ring, which combine PPG, accelerometers, and skin temperature sensors, and also last roughly a week per charge. 

\begin{figure}[htb]
  \centering
  \includegraphics[width=\linewidth]{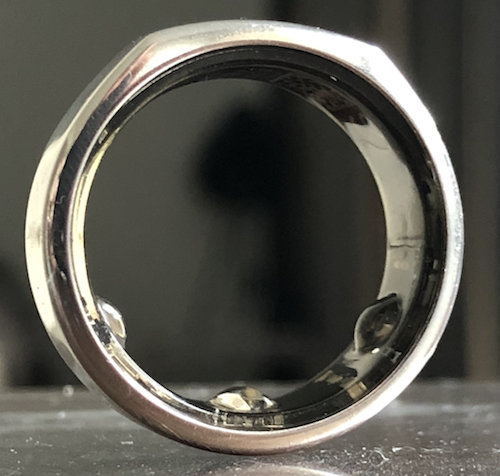}
  \caption{Oura Ring Generation 3 showing its internal sensors. Photograph by Tpnkl, licensed under CC BY-SA 4.0~\cite{OuraWeb}.}
  \label{fig:ouraRing}
\end{figure}
Altini and Kinnunen quantified what each ring signal contributes using 440 nights from 106 participants~\cite{Altini2021}. Four-class accuracy was 57\% with accelerometer features alone, 76\% after adding HRV features from PPG, and 79\% after adding finger temperature and circadian features that encode
time since sleep onset. 

Evidence from additional validation studies is more mixed. A recent single-night study found that the Oura Ring Gen3 achieved agreement with PSG of $\kappa = 0.65$, ahead of the Apple Watch ($\kappa = 0.60$) and Fitbit ($\kappa = 0.55$)~\cite{Robbins2024}, and a multi-night study of 96 adults reported similarly high per-stage accuracy~\cite{Svensson2024}. However, both studies were funded by Oura, and the independent multicenter comparison measured only $\kappa = 0.35$ for the Oura Ring~3~\cite{Lee2023}. Thus, although rings offer advantages in comfort and battery life relative to other wearable form factors, whether they are more accurate than watches remains unsettled.
\subsection{Vibration}
Vibration-based systems move the sensor from the body to the bed: the mattress, the bed frame~\cite{wu2026body}, the pillow, or surrounding floor structures~\cite{codling2024flohr}. Various sensor structures, including a pressure-sensitive film~\cite{nam2016sleep}, load cells~\cite{Mitsukura2020}, geophones~\cite{Yin26ABreath, zhang2026interactive}, or a combination thereof, pick up three overlapping signals: gross body movement, respiration, and ballistocardiogram (BCG), which is the small recoil of the body due to each heartbeat~\cite{jia2017monitoring}. Once heartbeat and breathing intervals are acquired, sleep staging can continue exactly as discussed for the wearable form factors.  The main difficulty lies in recovering these signals. The BCG J-peak is far less distinct than the ECG R-peak; its shape is affected by both posture and mattress characteristics, and it is heavily corrupted by movement artifacts. A range of time-domain, wavelet, empirical mode decomposition, and learning-based methods have been proposed to extract beats from BCG \cite{Sadek2019}. 

SleepNetZero by Li et al.~\cite{Li2024} presents a large-scale evaluation of BCG-based sleep staging against PSG. This study utilized a thin piezoelectric pad placed underneath the pillow, sampled at 500~Hz. One of the main objectives of the study was to avoid collecting a large BCG dataset and instead utilize a subset of PSG recordings from the National Sleep Research Resource (NSRR) for their machine learning model. Heartbeat, respiration rate, and movement components from 12,393 PSG recordings collected from 9,637 participants were used to train the model, which was then applied to these same extracted signals from BCG.  Three ResNet feature extractors
process different combinations of these components, and their outputs feed a six-layer Transformer encoder that models context across the night before a classifier assigns each 30-second epoch to one of the five AASM stages. On the withheld PSG data, the model reached 80.3\% accuracy ($\kappa = 0.72$). On 265 hospital nights recorded simultaneously with BCG and PSG, accuracy dropped to about 70\% ($\kappa = 0.59$), which quantifies the cost of the noisier bed signal. Notably, this is a five-class result, which most wearable studies do not attempt.

Commercial devices include the Withings Sleep Analyzer, Sleeptracker AI, EarlySense, and Emfit QS. The Withings device is an air bladder connected to a pressure sensor mounted underneath the mattress, and is also coupled with a microphone. It was initially designed for sleep apnea screening and can detect moderate-to-severe sleep apnea with 88\% sensitivity and 89\% specificity \cite{Edouard2021}. Its staging performance is more modest. A Withings-sponsored study showed 63\% four-class accuracy ($\kappa = 0.49$) \cite{Stefanos2026}, but a multicenter comparison of 11 devices measured $\kappa = 0.25$,  below every wearable that was tested \cite{Lee2023}. 

Vibration sensing has clear advantages: nothing is worn, nothing needs to be charged, and the sensor can run unattended for years, which suits long-term and elderly monitoring.  Its limitations follow from the indirect coupling. Signal quality depends on mattress type, sensor placement, and sleeping position; it is heavily affected by vibrations introduced by bed partners or pets; and distinguishing between different individuals remains challenging. Since the model in the chestband section consumes only inter-beat intervals, the same classifier has already been adopted in a mattress-based system~\cite{Topalidis2023}, suggesting that wearable and vibration-based systems may converge on shared cardiorespiratory models that differ mainly in front-end signal processing.

\subsection{Acoustic}
Acoustic approaches involve a microphone, typically from a smartphone located on a nightstand, and come in two forms. Passive systems listen for breathing, snoring, and movement sounds, while active systems use the speaker as a sonar: it emits inaudible chirps while the microphone tracks the echo from the moving chest wall. 

Some of the earliest forms of smartphone sleep sensing included event detection. iSleep used the phone's microphone to detect body movement, snoring, and coughing, and estimated sleep efficiency from movement alone \cite{Hao2013}. Dafna et al. showed that breathing sounds also carry useful information. Using a directional microphone mounted about one meter above the bed and 67 features per epoch, they achieved 86.9\% accuracy ($\kappa = 0.69$) for Wake, NREM, and REM on 250 sleep-lab patients, or  82.2\% ($\kappa = 0.59$) when restricted to real-time classification~\cite{Dafna2018}.  Hong et al. later applied deep learning to Mel spectrograms of whole-night audio, reaching  70\% four-class agreement ($\kappa = 0.53$) on 1,154 PSG recordings and 68\% on smartphone recordings~\cite{Hong2022}. 

The primary obstacle is noise. Tran et al.\ trained on hospital audio mixed
with 8,255 home noise clips and used consistency training, improving three-class accuracy on 45 home PSG nights from 69.2\% to 76.2\%~\cite{Tran2023}. Both studies come from Asleep Inc., whose consumer app SleepRoutine achieved the highest agreement ($\kappa = 0.56$) of all 11 trackers in the multicenter comparison above, ahead of every watch, ring, and mattress sensor~\cite{Lee2023}. However, because Asleep Inc. authors co-wrote that comparison, these results should be interpreted with this potential conflict of interest in mind. 

Active sonar was introduced by ApneaApp, which sweeps 18--20~kHz FMCW chirps from the phone speaker and measures breathing from reflections up to about one meter away~\cite{Nandakumar2015}. It detected apnea events in 37 patients with high agreement with PSG (AHI ICC~$= 0.98$). However, it did not stage sleep. Total sleep time was estimated from movement alone, with a mean error of 36 minutes.

The primary benefit of smartphone-based acoustic sensing is that it requires no additional hardware beyond a phone, making it a low-cost and accessible form factor. Its main drawbacks are privacy, since an always-on microphone records the bedroom, sensitivity to background noise,  and the difficulty of distinguishing between sounds of multiple people in the room or bed.

\subsection{RF}
Radio frequency (RF) is another contactless approach to sleep staging. Typically, movement is quantized from deviations in the RF spectrum, and a data pipeline is built to infer sleep stages from movement. It is one of the least intrusive approaches and can be implemented using either specialized radar equipment or commodity Wi-Fi.

\begin{figure}[htb]
  \centering
  \includegraphics[width=\linewidth]{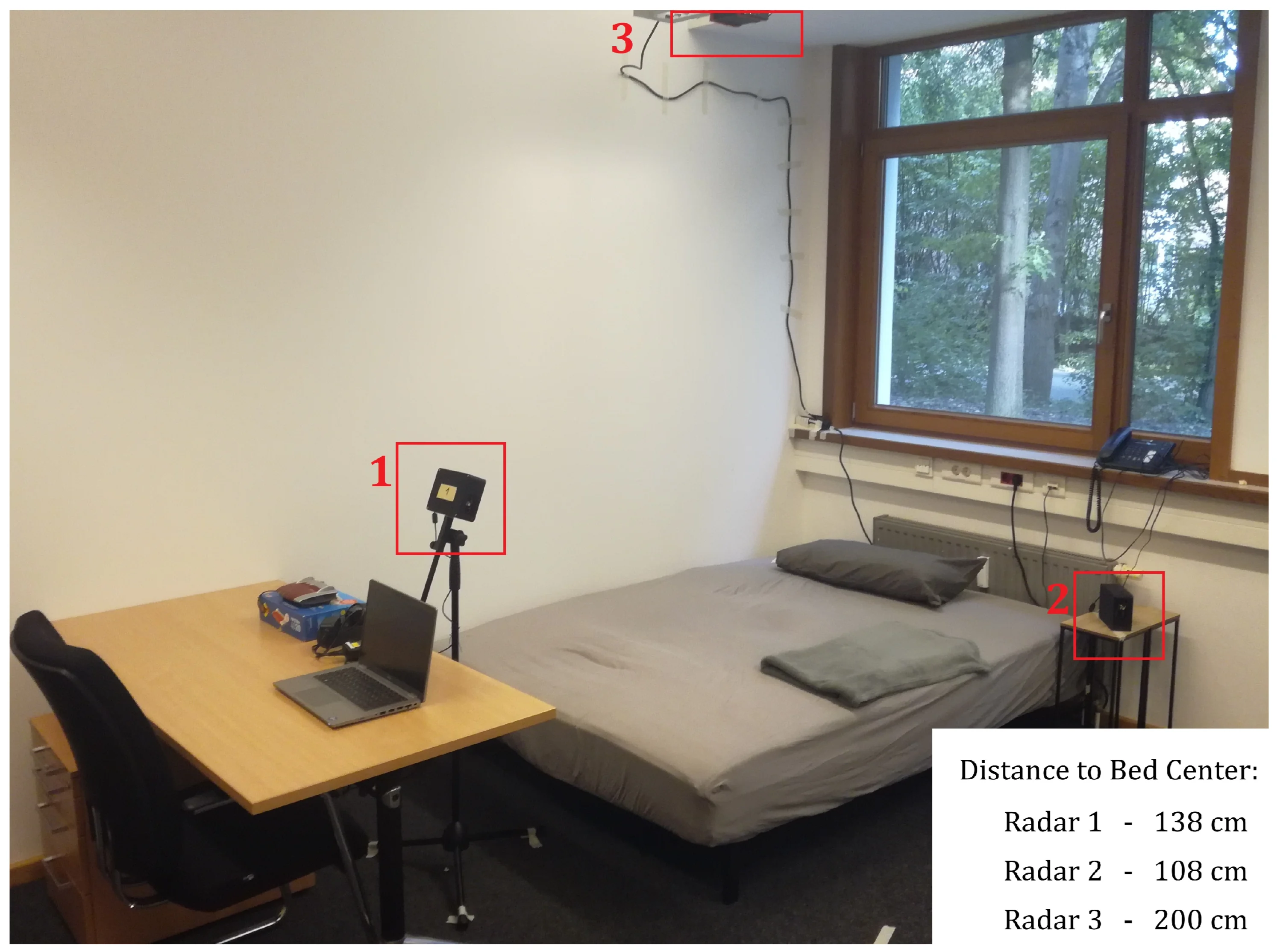}
  \caption{Example radar sensor placements for contactless vital sign monitoring during sleep. Reproduced from~\cite{RadarPositioning2024} under the CC BY 4.0 license.}
  \label{fig:dopplesleep}
\end{figure}

\textbf{DoppleSleep} by Rahman et al. is a sleep staging pipeline using a K-band 24~GHz Doppler radar as a sensor to detect physical movement, breath, and heart rate~\cite{Rahman15DoppleSleep}. For physical movement, the baseband signal was low-passed at 3~Hz, from which the RMS energy identifies movement, and zero crossing rate differentiates it from environmental vibrations (e.g. from an air conditioning unit). For breath and heart rate, two Butterworth band-pass filters tuned to their respective typical frequencies are employed. Fast Fourier transform (FFT) was used to find the dominant frequency in the passband. Rahman et al. found that placing the radar below the bed had the best accuracy, and placing it to the side resulted in the lowest accuracy.

For validation, 8 participants generated 110 hours of sleep data over two nights. Instead of PSG, the reference signals were obtained from wearables, including the Zeo EEG Headband, Hexoskin biometric shirt, and Actiwatch activity tracker. The paper claims that DoppleSleep achieved 86\% accuracy on activity detection within 5-minute windows, 1.98~cpm MAE on breathing rate, and 3.29~bpm MAE on heart rate. The latter two signals were measured only when there was no physical activity, and variability was not evaluated.

The three signals were then used to train two binary classifiers, the first between sleep and wake, the second between REM and NREM, with a resolution of 5 minutes for both. Missing breathing rate and heart rate (during physical activity) were filled in with spline interpolation. For both classification tasks, random forests achieved the best performance, with F1 scores of 89.1\% and 80.2\%, respectively. Using a subset of signals (e.g. movement only, or breathing rate and heart rate only) had worse performance, demonstrating the benefit of combining all three signals in the evaluated system.

The entire data pipeline from radar input to sleep staging (and downstream metrics such as sleep efficiency) was lightweight enough to run on an ARM microcontroller and as a smartphone application. DoppleSleep was one of the earliest works on contactless sleep staging using RF. However, its limitations are apparent: it requires a specialized Doppler radar, has only 5-minute resolution compared to the conventional 30-second epochs used in PSG, and cannot distinguish among NREM stages N1--N3. In addition, the evaluation involved few participants and limited data, and used potentially inaccurate consumer-grade wearables instead of PSG as the reference.

To eliminate the need for specialized equipment, further research was done with commodity Wi-Fi. One notable example is \textbf{WiFi-Sleep}~\cite{Yu21WiFiSleep}. Its underlying measurement is Wi-Fi channel-state information (CSI). Respiratory motion modulates the received Wi-Fi signal, which the system uses to estimate breathing. Movement-related signal changes are also used to distinguish wake/sleep and contribute to sleep-stage inference. The algorithm fuses autocorrelation functions of CSI amplitudes using maximal-ratio combining (MRC), an approach intended to reduce blind-spot effects in radio sensing. Features are extracted using principal component analysis (PCA). A CNN-BiLSTM (bidirectional long short-term memory) neural network classifier was built to classify four sleep stages: wake, light sleep, deep sleep, and REM. Additional constraints were imposed to prevent unrealistically fast or unusual transitions.

\begin{figure}[htb]
  \centering
  \includegraphics[width=\linewidth]{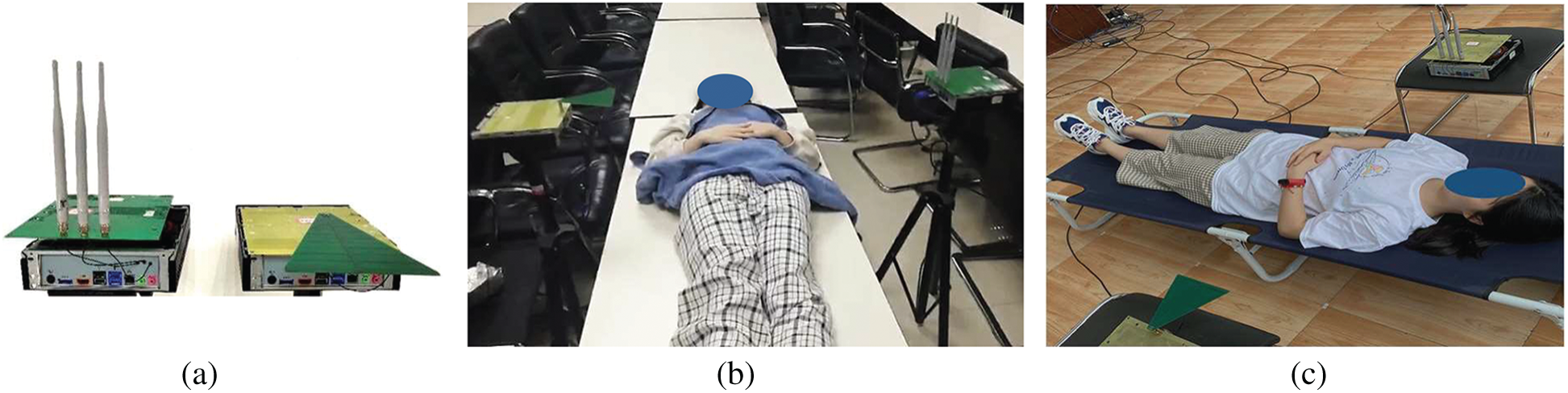}
  \caption{Example experimental setup for commodity Wi-Fi-based sleep monitoring. Reproduced from Yang et al.~\cite{Yang2021WiFiApnea} under the CC BY 4.0 license.}
  \label{fig:wifisleep}
\end{figure}

The experiment was conducted using two PCs with Wi-Fi cards, one transmitting and one receiving. CSI was captured on the receiver side. Twelve participants generated 19 nights of data. Similar to DoppleSleep, respiratory detection was performed only when no movement occurred; the detection rate was 97.8\%, the MAE was 0.23~cpm, and the 90th-percentile error was 0.29~cpm. Body movement detection was considered accurate if more than 50\% of the detected duration overlapped with the ground truth. Body movement detection achieved accuracies of 86.8\% and 95.3\% for major body movements (MBM) and periodic limb movements (PLM), respectively.

The sleep stage classifier was trained with data from 5 participants and tested with data from the other 7. Against a ground truth of PSG and infrared cameras, WiFi-Sleep achieved an accuracy of 81.8\%, but F1 scores were not given.

Although WiFi-Sleep is a significant improvement in terms of hardware availability, limitations of this work include a relatively small participant pool, parameters that require manual tuning, and lack of discussion on the optimal placement of the Wi-Fi transceivers and radiation exposure safety.

\section{Comparison and Discussion}\label{sec:discussion}

\begin{table*}[t]
\caption{Comparison of sleep staging systems by sensing modality. EBE = epoch-by-epoch; Acc = accuracy;
$\kappa$ = Cohen's kappa; IBI = inter-beat interval; HRV = heart rate variability; BCG = ballistocardiogram;
BM = body movement; CSI = channel state information; HR = heart rate; RR = respiratory rate; RRV = respiratory rate variability; IMU = inertial measurement unit; MAE = mean absolute error; bpm = beats per minute; cpm = cycles per minute; n.r. = not reported.}
\label{tab:comparison}
\scriptsize
\setlength{\tabcolsep}{3pt}
\renewcommand{\arraystretch}{1.15}
\begin{tabular}
{@{}p{1.8cm}p{1.6cm}p{1.6cm}p{1.6cm}p{2.6cm}p{1.6cm}p{2.0cm}p{3.3cm}@{}}
\toprule
\textbf{Study} & \textbf{Modality} & \textbf{Signals Collected} & \textbf{Signals Inferred} & \textbf{Data Pipeline} & \textbf{Classification} & \textbf{Ground Truth} & \textbf{Evaluation} \\
\midrule
Dreem Headband (2020)~\cite{Arnal20Dreem} & Wearable Headband & EEG, IMU, HR & RR, RRV & Recurrent NN, LSTM & 5 & PSG (Consensus of 5 human scorers) & HR 1.2 bpm MAE\newline RR 0.3 cpm MAE\newline EBE 83.5\% accuracy, 83.8\% F1 \\
Virtual Sleep Lab, Topalidis (2023)~\cite{Topalidis2023} & Chest strap (Polar H10) & Single-lead ECG & IBI & IBI cleaning, 2~Hz z-scored; multi-resolution CNN + BiLSTM + attention & 4 & PSG, automatic (Sleepware G3) & H10 Acc 80.3\%, $\kappa = 0.69$ \\
Wulterkens (2021)~\cite{Wulterkens2021} & Wrist (Philips sensor) & PPG, accelerometer & HRV, movement counts & 3-layer BiLSTM & 4 & Clinical PSG (292 patients) & Acc 76.4\%, $\kappa = 0.62$ \\
Altini (2021)~\cite{Altini2021} & Ring (Oura) & Accelerometer, PPG, temperature & HR, HRV, breathing & Epoch features; LightGBM & 2, 4 & PSG (440 nights) & Acc 79\% (4); 96\% (2)\\
Mitsukura (2020)~\cite{Mitsukura2020} & Bed-leg load cells & BCG & IBI, HRV & Beat detection; logistic regression & 4, 5 & Expert PSG (100 nights) & Acc 89\% (4), 78\% (5) \\
SleepNetZero, Li (2024)~\cite{Li2024} & Piezo pad under pillow & BCG & Heartbeat, breathing, movement & 3 ResNets + Transformer; zero-shot from PSG & 5 & Hospital PSG (265 nights) & Acc 70\%, $\kappa = 0.59$ \\
Dafna (2018)~\cite{Dafna2018} & Mic $\sim$1 m above bed & Audio & Breathing, movement, noise & 67 features; NN ensemble & 3 & Lab PSG (250 patients) & Acc 86.9\%, $\kappa = 0.69$ \\
Tran (2023)~\cite{Tran2023} & Smartphone & Audio & n.r. & HomeSleepNet + consistency training & 3 & Home PSG (45 nights) & Acc 76.2\%, 71\% F1 \\
DoppleSleep (2015)~\cite{Rahman15DoppleSleep} & RF & Baseband RF & HR, RR, BM & LPF, FFT, Random Forest & 3 (two binary classifiers) & Data from wearables (110 hours) & HR 3.29 bpm MAE\newline RR 1.98 cpm MAE\newline BM 86\% Acc\newline EBE (5 min resolution) 89.1\% F1 between sleep \& wake, 80.2\% between REM and NREM \\
WiFi-Sleep (2021)~\cite{Yu21WiFiSleep} & RF & Wi-Fi CSI & RR, BM & CNN, BiLSTM & 4 & PSG, IR camera (19 nights) & RR 0.23 cpm MAE\newline BM 86.8\%, 95.3\% for two types\newline EBE 81.8\% Acc \\
\bottomrule
\end{tabular}
\end{table*}

As shown in Table~\ref{tab:comparison}, there is a clear trade-off between physiological specificity and convenience. Among the reviewed form factors, the EEG headband directly measures neural activity used in clinical sleep staging, and the benefits of direct measurement are shown by the Dreem headband approaching human-scorer agreement on all five stages~\cite{Arnal20Dreem}. All other modalities infer stages from cardiovascular, respiratory, or movement signals, which provide limited information for distinguishing N1 from N2. Consequently, most other studies report results for only four classes. For heartbeat- and respiration-based systems, moving farther from the chest may reduce signal quality, while contactless sensing can introduce additional challenges that reduce prediction accuracy. For example, SleepNetZero fell from 80.3\% on PSG-derived signals to about 70\% on BCG~\cite{Li2024}. For systems that share similar IBI-based classifiers~\cite{Topalidis2023}, signal quality can be a major differentiating factor.

Reported results are also not directly comparable. Class count alone can substantially affect accuracy, as demonstrated by Mitsukura et al.~\cite{Mitsukura2020}, who obtained 89\% accuracy for four classes versus 78\% for five on the same nights. Ground truth labels also range from multi-scorer PSG to consumer wearables~\cite{Rahman15DoppleSleep}. Additionally, accuracy can hide poor wake detection, which is a common problem in wrist- and finger-worn sensors~\cite{Schyvens2025}. Finally, several research pipelines demonstrate higher reported performance than commercial devices~\cite{Kotzen2023,Lee2023}, and several of the most favorable results come from vendor-funded or vendor-co-authored studies~\cite{Robbins2024,Stefanos2026,Lee2023}.

\section{Open Challenges and Future Directions}\label{sec:future}
\textbf{Validation of Results.} Studies should report both five- and four-stage results with per-stage errors, use subject-independent splits over multiple nights at home, include clinical populations, and be replicated by third parties without conflicts of interest or financial ties to the device being evaluated. Public datasets would aid in this endeavor, yet the Dreem validation data are no longer accessible~\cite{Arnal20Dreem} and several large training sets are not public~\cite{Topalidis2023}.

\textbf{Proprietary firmware.} Because closed algorithms may change with updates, published validation results may not reflect the firmware a user is running. Studies should report firmware and app versions for commercial products, and, ideally, manufacturers should expose raw signals or derived measurements such as IBIs for independent evaluation.

\textbf{Five-class staging without EEG.} Distinguishing between N1 and N2 stages is difficult for cardiorespiratory systems on their own, and deep sleep remains their least reliable stage ~\cite{Topalidis2023}. Yet, SleepNetZero shows five-class
staging from BCG is feasible~\cite{Li2024}. Closing the gap between these systems and EEG will likely require additional, multimodal approaches, similar to how temperature and circadian features were shown to improve accuracy for the ring form factor~\cite{Altini2021}.

\textbf{Multi-occupant interference and privacy.} Due to the nature of contactless sensing, bed partners and pets can interfere with staging accuracy, and identifying individual sleepers remains challenging. Separating multiple sleepers and identifying contaminated recordings remain open problems. Microphones and RF sensing also record the entire environment, raising privacy and consent concerns. On-device processing that stores only derived features~\cite{Rahman15DoppleSleep} could help mitigate these issues.

\textbf{Cross-modal transfer.} Leveraging large existing PSG datasets and transferring trained models to new sensing modalities~\cite{Li2024,Topalidis2023} can reduce the need to collect new data for each device, but may come at the cost of reduced accuracy as demonstrated by the approximately 10-percentage-point drop in accuracy from PSG to BCG in SleepNetZero. Noise augmentation and consistency training, which improved home acoustic staging~\cite{Tran2023}, are promising ways to narrow this performance gap.

\section{Conclusion}\label{sec:conclusion}
This survey reviewed sleep stage monitoring through the physiological
signals, sensing modalities, and computational pipelines used to
approximate clinical polysomnography. Across wearable and contactless
systems, the principal trade-off is not simply accuracy versus cost,
but physiological specificity versus the practical burden of sustained
monitoring. EEG headbands capture neural activity directly and support
five-stage classification, but require nightly head-mounted sensing.
Chestbands, wrist devices, and rings offer alternative levels of
comfort and signal quality while inferring stages primarily from
cardiovascular and movement patterns. Bed-based, acoustic, and
radio-frequency systems eliminate on-body sensors, but introduce
dependence on the sleeping environment, sensor placement, and
interference from other occupants.

The reviewed evidence does not establish a universally best modality.
Reported accuracy must be interpreted alongside the classification
scheme, epoch duration, reference standard, study population, and
validation protocol. In particular, four-class results that combine
N1 and N2 are not directly equivalent to five-class staging, and
performance in controlled studies does not necessarily transfer to
unattended home use. Research prototypes and commercial products
also warrant separate consideration because proprietary algorithms,
software updates, and differences in validation can limit the
applicability of published results.

Future progress depends on independent, standardized evaluations
against PSG, with subject-independent testing, multi-night home
recordings, diverse participant populations, and transparent reporting
of stage-specific errors and signal failures. Shared datasets and
reproducible pipelines would help distinguish improvements in sensing
from improvements in classification, while cross-modal transfer offers
a promising way to reuse large PSG datasets for less intrusive
sensors. Ultimately, modality selection should reflect the intended
application: fine-grained assessment requires strong physiological
evidence, whereas longitudinal monitoring also depends on comfort,
reliability, and sustained use. Wearable and contactless systems are
therefore best understood as potential complements to PSG, rather
than interchangeable clinical replacements.
\printbibliography

\end{document}